# Structural origin of antiferroelectric-ferroelectric crossover in $PbZrO_3$ under biaxial strain with machine-learning molecular dynamics

Chih-Lun Hsu[1†], Ryotaro Sahashi[1†], Po-Yen Chen[1], Yinan Wang[1], and Teruyasu Mizoguchi[1,2]*

[1] *Department of Materials Engineering, The University of Tokyo, Bunkyo, Tokyo 113-8656, Japan*

[2] *Institute of Industrial Science, The University of Tokyo, Meguro, Tokyo 153-8505, Japan*

*E-mail: teru@iis.u-tokyo.ac.jp

[†] These authors contributed equally to this work.

The antiferroelectric (AFE) hysteresis of $PbZrO_3$ is sensitive to epitaxial strain, but its structural origin remains unclear. Using electric-field-induced molecular dynamics with a machine-learning potential (MACE-Field) that predicts structure-dependent Born effective charges, we investigated the hysteresis behavior and structural evolution of *c*-oriented $PbZrO_3$ under biaxial strain from −3% to +3% at 400 K. Tensile strain strengthens the in-plane antiparallel Pb displacements, increasing the AFE-to-ferroelectric (FE) switching field, whereas compressive strain enhances Pb off-centering along the field, producing square FE hysteresis loops. At −1% strain, where both antipolar and polar orders are suppressed, a nonpolar tilted phase emerges, exhibiting a double hysteresis loop despite having an atomic structure distinct from that of the AFE phase with spontaneous Pb displacement. These results reveal that the strain-induced hysteresis evolution is governed by the competition between in-plane antipolar order and out-of-plane polarization, providing an atomistic basis for strain engineering of $PbZrO_3$.

# 1. Introduction

Antiferroelectric materials have attracted considerable attention for applications such as high-energy-density capacitors, actuators, and electrocaloric cooling[1–4]. These applications rely on the characteristic double hysteresis loop, which arises from the reversible, field-induced switching between the antiferroelectric (AFE) and ferroelectric (FE) phases[5,6]. $PbZrO_3$ (PZO) was the first material identified as antiferroelectric[5–7] and remains an extensively studied prototype, serving as the parent compound of many Pb-based antiferroelectrics[1,8]. Below the Curie temperature, approximately 506–508 K[5,9], PZO adopts the orthorhombic *Pbam* structure, in which Pb ions are spontaneously displaced from the centers of their $O_{12}$ cages antiparallel along $[110]_{pc}$, which constitute the dominant local dipoles, forming an ↑↑↓↓ modulation along $[\bar{1}10]_{pc}$[4,10,11]. Under an applied field, the *Pbam* AFE phase transforms into a rhombohedral FE phase with polarization along $\langle 111 \rangle_{pc}$[12], identified as *R*3*c* in $PbZrO_3$-based ceramics and PZO films[13,14].

Because the energy difference between the AFE phase and the FE phase is extremely small[15], the phase stability of PZO is highly sensitive to strain, making epitaxial strain a key means of tuning its phase switching and hysteresis behavior[8,16,17]. Experimentally, tensile strain stabilizes the AFE phase and yields ideal double loops with nearly zero remanent polarization[10,17], whereas compressive strain increases the remanent polarization and can even produce ferroelectric-like loops[18]. First-principles calculations support this trend energetically, showing that compression favors the FE phase, whereas tension makes the AFE phase the ground state[19].

However, how strain determines the evolution of the PZO hysteresis loop through changes in the atomic structure remains unclear. Experimentally, strain is tuned through film thickness or substrate choice, which simultaneously alters size and interface effects, and relaxation introduces defects and inhomogeneous strain[18,20,21] , so the effect of strain itself is difficult to isolate[12,22]. Computationally, static calculations of strained PZO, either from first principles or with machine-learning potentials (MLPs), have been limited to energy comparisons at 0 K[10,19] , while molecular dynamics (MD) simulations have computed either hysteresis loops without strain[23,24] or strained structures without their hysteresis loops [25,26]. Consequently, studies that obtain both hysteresis loops and atomic structures under the same biaxial strain are still lacking.

Obtaining both requires electric-field-induced MD that accurately describes how the field couples to the local structure. Ab initio MD provides this accuracy but is computationally expensive, and electric-field-induced study of PZO has been limited to cells of about 80 atoms[27]. In previous electric-field-induced MD studies using MLPs that predict only energies and forces, electric-field-induced forces have been evaluated using fixed effective charges, neglecting their dependence on the local structure.[23,24,26]. MLPs based on MACE-Field[28] predict both atomic forces and structure-dependent Born effective charges (BECs), enabling electric-field-induced MD simulations that account for changes in BECs with the local structure. They have been used to simulate field-induced polarization switching in ferroelectrics such as $BaTiO_3$ and $Hf_{0.5}Zr_{0.5}O_2$[29–31].

In this work, we perform electric-field-induced MD simulations with a MACE-Field model fine-tuned for PZO to investigate the effect of biaxial strain from −3% to +3% on *c*-oriented PZO. This range covers the in-plane strains realized experimentally (up to about +1.7%) and extends beyond them to reveal the full trend[10,16–18]. In this orientation, the antiparallel Pb displacements lie in-plane, perpendicular to the out-of-plane field[10,32], which allows the in-plane antipolar order and the polarization along the field to be tracked separately. Combining these order parameters with the loop shape and switching field, we directly link the evolution of the hysteresis loop to strain-induced structural changes.

# 2. Computational methods

## 2.1 Reference data

Reference data were obtained from first-principles calculations using the Vienna Ab initio Simulation Package (VASP)[33–35] with the PBEsol[36] functional and PAW potentials. To sample diverse local environments, 40-atom cells of five $PbZrO_3$ polymorphs, *Pbam*, *Pba2*, *Amm2*, *Pnma*, and $Pm\bar{3}m$, were heated from 1 to 1000 K by on-the-fly machine-learning[37] MD in VASP. These NPT runs used a Langevin thermostat with a friction coefficient of 10 $ps^{-1}$ and 10,000 steps of 1.5 fs, with a cutoff of 900 eV, a Γ-centered $4×4×4$ $k$-mesh, and a Gaussian smearing of 0.05 eV. The 3,091 configurations selected during the on-the-fly machine-learning MD simulations, comprising 601 from *Pbam*, 587 from *Pba2*, 654 from *Amm2*, 640 from *Pnma*, and 609 from $Pm\bar{3}m$ structures, were recalculated with DFPT[38,39] at a cutoff of 800 eV, a Γ-centered $3×3×3$ $k$-mesh, and an energy tolerance of $10^{-5}$ eV to obtain energies, forces, and BECs. They were randomly split into a training/validation pool (80%) and a held-out test set (20%); within the pool, 90% was used for training and 10% for validation, which guided early stopping and model selection.

## 2.2 MACE-Field model

A MACE-Field model that describes energies, forces, and BECs within a single equivariant network was fine-tuned from the MACE-MP-0a large[40] foundation model. We used a radial cutoff of 6.0 Å, the AMSGrad optimizer with an initial learning rate of 0.01, a batch size of 4, and the universal_field loss with weights of 10, 10, and 100 for energy, forces, and BECs. An exponential moving average of the parameters (decay 0.99) was applied, and training was stopped once the validation loss had not improved for 20 epochs; the checkpoint with the lowest validation loss (epoch 230) was adopted.

The model reproduces the DFT energies, forces, and BECs with mean absolute errors (MAEs) of 0.16 meV/atom, 7.5 meV/Å, and $6.1 \times 10^{-3}$ e, respectively ($R^2 \geq 0.9996$; Fig. S1). Phonon dispersions of the five polymorphs, computed with the finite-displacement method[41], also agree with DFT (Fig. S2), with MAEs over all branches of 0.056, 0.054, 0.068, and 0.089 THz for *Pbam*, *Pba*2, *Pnma*, and *Amm*2, respectively. The cubic $\mathrm{Pm\overline{3}m}$ phase gives a larger MAE of 0.26 THz, mainly arising from the modes with imaginary frequencies, although the positions of these imaginary modes are still reproduced. These results indicate that the model captures both the potential energy surface and the lattice dynamics of $PbZrO_3$ with near-DFT accuracy.

## 2.3 Simulation cell and geometry

We use the orthorhombic axes of the standard *Pbam* setting: $a_o \parallel [110]_{pc}$, $b_o \parallel [\overline{1}10]_{pc}$, and $c_o \parallel [001]_{pc}$ (Fig. 1(a)). In the AFE phase, Pb is displaced antiparallel along $a_o$ with an ↑↑↓↓ modulation along $b_o$. We model a *c*-domain, in which $c_o$ is normal to the film plane and parallel to the applied field, while $a_o$ and $b_o$ lie in the plane[10].

All electric-field-induced MD simulations used a 3×3×3 *Pbam* supercell (1080 atoms) with edges along $a_o$, $c_o$, and $b_o$. This size was chosen from cooling simulations (600 to 0 K at 1 K/ps) of 1×1×1 to 4×4×4 supercells (Fig. S3, Table S1): the 3×3×3 and 4×4×4 cells reach the same *Pbam* structure with comparable antipolar amplitudes, tilt angles, and lattice parameters, and give $T_c$ = 504 and 502 K from fits to the squared antipolar Pb amplitude (Note S1), close to the experimental value of about 506–508 K[5,9].

Biaxial strain from −3% (compressive) to +3% (tensile) was imposed by scaling in-plane lattice lengths $a_o$ and $b_o$ by the same factor of 0.97 to 1.03 relative to the equilibrium lattice of unstrained *Pbam* at 400 K ($a_o$ = 5.887 Å, $b_o$ = 11.775 Å), obtained by averaging the cell over the last 30 ps of a 35 ps field-free NPT run. This range covers the experimentally realized strains[10,16–18] and extends beyond them to capture the full trend; note that strain here is defined relative to the simulated lattice at 400 K rather than to the experimental bulk lattice. The in-plane lengths were then fixed, while the out-of-plane length $c_o$ and the shear components were free to relax, mimicking the mechanical boundary condition of an epitaxial film (Fig. 3(a)).

## 2.4 Electric-Field-Induced MD

MD simulations were performed with ASE[42] at 400 K, well within the AFE phase of the model ($T_{\mathrm{c}} \approx 504$ K). Following the method of Chen et al.[29],[43], the field-induced force derived from the BECs predicted by the same MACE-Field model was added to the interatomic force:

$$F_i = F_i^{\mathrm{MLP}} + eZ_i^* \cdot E \tag{1}$$

where $F^{\mathrm{MLP}}$ is the interatomic force predicted by MACE-Field MLP, $e$ is the elementary charge, $Z^*$ is the BEC re-evaluated every 10 steps, and $E$ is the external electric field. Trajectories were integrated with a time step of 1 fs in the NPT ensemble, using the Nosé–Hoover thermostat and the Parrinello–Rahman barostat[44],[45] with characteristic times of 25 and 75 fs, respectively, under zero external stress. Model inference was performed in single precision using cuEquivariance.

The field was applied along $c_{\mathrm{o}} \parallel [001]_{\mathrm{pc}}$ to the strained *Pbam* supercell (Fig. 3(a)) as a triangular wave, $0 \rightarrow -1 \rightarrow +1 \rightarrow 0$ MV/cm, at a sweep rate of $2.5 \times 10^{-6}$ MV/(cm·fs). Although this rate is several orders of magnitude faster than those used in experiments, as is typical of MD simulations, it was chosen to keep the simulations computationally tractable, and its effect was examined over 0.5–10 times this rate (Fig. S4). AFE to FE critical field ($E_{\mathrm{AFE \rightarrow FE}}$) varies approximately linearly with $\log_{10}(\mathrm{rate})$ while saturated polarization ($P_{\mathrm{s}}$) is nearly rate independent. During the sweep, the polarization was evaluated every 100 steps as

$$P = \left(\frac{e}{V}\right) \sum_i Z_i^* \, \Delta u_i \tag{2}$$

where $V$ is the cell volume and $\Delta u_i$ is the displacement of atom $i$ from its site in the unstrained centrosymmetric *Pbam* reference, with periodic images resolved by the minimum-image convention. The $P$–$E$ loops shown in this work plot the component of $P$ along the field ($c_{\mathrm{o}}$), denoted $P$ hereafter.

The cycle was repeated until consecutive loops coincided, and the stabilized loop was used for analysis. For structural analysis, the strained supercell at zero field and the structure at −1 MV/cm taken from the analyzed cycle were each equilibrated for 35 ps at the corresponding constant field at 400 K and averaged over the last 30 ps to suppress thermal fluctuations.

Using the same protocol, we computed hysteresis loops of unstrained PZO between 350 and 500 K. The double-loop character disappears between 475 and 500 K (Fig. S5), consistent with the estimated transition temperature of the model (Sec. 2.3). Below 400 K, a finite remanent polarization appears and grows upon cooling, as also reported at 375 K by Motseyko et al. using MLP-MD and tentatively attributed to the high sweep rates inherent to MD, the energy barrier for recovering the *Pbam* phase, and the defect-free simulation cell[24]. At 400 K, by contrast, a typical AFE double hysteresis loop is obtained, providing a suitable reference for examining strain effects on the AFE phase and enabling direct comparison with that study (Sec. 3.1). We therefore adopted 400 K for all simulations.

## 2.5 Analysis

***P–E loops smoothing.*** To reduce thermal noise, each sweep branch was divided into 80 field bins of 0.025 MV/cm, and $P$ was averaged within each bin (~100 samples). Averaging in field rather than in time avoids the lag introduced by a time-domain filter and keeps the branches separate; derivatives were taken after a three-bin moving average.

***Switching field.*** The switching field was defined as the maximum of $\mathrm{d}|P(E) - P(0)|/\mathrm{d}|E|$, where $P(0)$ is the polarization at the $E = 0$ end of each of the four sweeps ($0 \rightarrow \pm E_{\mathrm{max}}$ and $\pm E_{\mathrm{max}} \rightarrow 0$). Here, all components of the polarization vector are considered rather than only the component along the field, because the field-induced FE phase is polarized along $[11\bar{1}]_{\mathrm{pc}}$ and thus also has an in-plane component. From a polar phase ($|P(0)| \geq 15$ $\mu\mathrm{C/cm^2}$), the switching field gives the coercive field $E_{\mathrm{c}}$; from an AFE state, such as the unstrained structure, it gives $E_{\mathrm{AFE \rightarrow FE}}$. A sweep was counted as switching only if $|P - P(0)|$ increased by at least 15 $\mu\mathrm{C/cm^2}$ within ±0.1 MV/cm of the peak; otherwise the switching field was considered to exceed $E_{\mathrm{max}}$. The $\mathrm{d}|P(E) - P(0)|/\mathrm{d}|E|$ to $E$ curves of all analyzed loops are shown in Fig. S6.

***Local Pb displacement.*** The local Pb displacement was characterized by the displacement of each Pb relative to the centroid of its 12 nearest O atoms ($\mathrm{O_{12}}$ cage), evaluated on the time-averaged structures.

***Antipolar amplitude $A_{\mathrm{AFE}}$.*** The antipolar order was quantified by the amplitude $A_{\mathrm{AFE}}$, defined from the Fourier transform of the in-plane Pb displacements. For each Pb ion $j$ ($j =$ 1, …, $N$; $N = 216$) at pseudocubic cell $n_j$, let $u_j$ be its in-plane displacement from the center of its $O_{12}$ cage. We compute

$$\tilde{u}(q) = \frac{1}{N} \sum_{j} u_j \mathrm{e}^{2\pi \mathrm{i} q \cdot n_j} \tag{3}$$

for all wave vectors $q$ allowed by the supercell, and its power $P(q) = |\tilde{u}(q)|^2$. An antipolar pattern gives sharp peaks in $P(q)$ at $q \neq 0$, whereas thermal noise gives a flat background, which we take as the median power over $q \neq 0$, $P_{\mathrm{n}}$. We define

$$A_{\mathrm{AFE}} = \left[ \sum_{q \neq 0, P(q) > 10P_{\mathrm{n}}} (P(q) - P_{\mathrm{n}}) \right]^{1/2}. \tag{4}$$

By Parseval’s theorem, $\Sigma_q P(q)$ equals the mean-square displacement $(1/N)\Sigma_j |u_j|^2$. $A_{\mathrm{AFE}}$ is therefore the root-mean-square amplitude of the ordered antiparallel Pb displacement, independent of the modulation wave vector; for example, an ↑↑↓↓ pattern with displacement $\pm u$ gives $A_{\mathrm{AFE}} = u$. The thermal background alone corresponds to an amplitude of $[(N - 1)P_{\mathrm{n}}]^{1/2} \approx 0.04$ Å (dotted line in Fig. 4(b)).

***Net Pb off-centering along $c_{\mathrm{o}}$.*** The net Pb off-centering along $c_{\mathrm{o}}$ was obtained as the absolute value of the $\mathrm{c}_{\mathrm{o}}$ component of the local Pb displacement averaged over all 216 Pb ions. Antiparallel or random displacements cancel in the average, so a finite value indicates a net polarization along the field.

# 3. Results and discussion

## 3.1 Hysteresis loop behavior on unstrained PZO

We first compare the AFE→FE switching field $E_{\mathrm{AFE} \rightarrow \mathrm{FE}}$ and the saturation polarization $P_{\mathrm{s}}$ at 400 K with a previous MD study[24] and with room-temperature experimental data compiled by Milesi-Brault et al.[12] for films under an out-of-plane field.

Because the pseudocubic {001} planes are equivalent in the cubic parent phase, $(001)_{\mathrm{pc}}$- and $(100)_{\mathrm{pc}}$-oriented films may contain both *c*- and *ab*-oriented domains; we include all such films[16,46–53], together with the explicitly *c*-oriented $(001)_{\mathrm{o}}$ and $(002)_{\mathrm{o}}$ films[12,54]. Since $P_{\mathrm{s}}$ has no unique experimental definition and the reported values were obtained at different maximum fields, we take it as the polarization along the field at 1 MV/cm, as shown in Fig.

1(b); the comparison is therefore approximate, and our value is expected to lie toward the upper end of the experimental range.

Four switching events from two independent simulations give average values of $E_{\mathrm{AFE \to FE}}$ = 0.419 MV/cm and $P_s$ = 36.6 $\mu C/cm^2$ (Fig. 1(b); individual values in Fig. S6(a)), both within the range of the experimental data (Fig. 1(c)). Because $E_{\mathrm{AFE \to FE}}$ depends on the sweep rate, this agreement should be regarded as semi-quantitative; nevertheless, $E_{\mathrm{AFE \to FE}}$ remains within the experimental range over the entire sampled range of rates (0.325–0.529 MV/cm; Fig. S4(a)), indicating that our MD reasonably reproduces the hysteresis behavior of PZO thin films. Motseyko et al.[24], who used an MTP potential with fixed BECs, obtained $E_{\mathrm{AFE \to FE}}$ = 0.420 MV/cm at a sweep rate about three times faster than ours, lower than the 0.463 MV/cm we obtain at the same rate in Fig. S4(a). $P_s$ was not reported by them; reading their *P–E* loop at 1 MV/cm according to our definition gives about 44 $\mu C/cm^2$, slightly above the experimental range. In contrast, our $P_s$ is nearly independent of the sweep rate, varying by less than 4% between 0.5 and 10 times the standard rate (Fig. S4(b)), and remains within the experimental range even at the rate used in that study. The difference may originate from the different interatomic potentials, MACE-Field and MTP, and from the treatment of BECs, which depend on the local structure in our model but are fixed in that study.

Our model thus reproduces both quantities within the experimental range, which supports its use for the analyses of the switching mechanism and strain effects below.

## 3.2 Local switching pathway on unstrained PZO

Having confirmed that the MD reproduces the macroscopic hysteresis of PZO, we next examine whether the microscopic transition pathway underlying the loop is reasonable.

The initial state is the *Pbam* AFE phase. As shown in Fig. S7(a), Pb ions are displaced along $\pm a_o$ ($\parallel [110]_{pc}$) within the $a_o$–$b_o$ plane and form a periodic ↑↑↓↓ antiparallel arrangement along $b_o$. At $E = -1$ MV/cm, the system transforms into the $R3c$ FE phase (Fig. S7(b)), in which the antiparallel arrangement disappears and the Pb ions are displaced uniformly along $+a_o$ and $-c_o$, giving a polarization close to $[11\bar{1}]_{pc}$, consistent with the field-induced FE phase of PZO reported previously[14].

To follow the microscopic process of the AFE→FE transition, we project the directions of the Pb displacements onto a pole figure centered on the field direction $[00\bar{1}]_{pc}$ (Fig. 2(b)); points closer to the center make smaller angles with the field, and points on the same concentric circle make the same angle. Only the snapshots between the start and end point of switching, as marked in Fig. 2(a), are included, so the distribution approaches, but does not reach, the initial and final directions shown in Fig. S7. Under the field, Pb displacements starting near $[110]_{pc}$ rotate by a small angle toward the field and converge on $[11\bar{1}]_{pc}$, whereas those starting near $[\bar{1}\bar{1}0]_{pc}$ pass near $[\bar{1}\bar{1}\bar{1}]_{pc}$ and the field direction $[00\bar{1}]_{pc}$ before also converging on $[11\bar{1}]_{pc}$. The displacement directions are distributed continuously along these paths without noticeable clustering. Moreover, each of the four switching events is completed with a single dominant switching peak (Fig. S6(a)). These results show that the system transforms directly from *Pbam* to *R3c* by continuous polarization rotation without passing through a metastable intermediate phase, consistent with previous atomistic simulations and experiments reporting single-step switching in *c*-domain PZO[10].

To examine whether this rotation path is energetically feasible, we extracted the *Pbam* structure at zero field and the *R3c* structure at $E = -1$ MV/cm from the MD trajectories (3 × 3 × 3 supercell, 1080 atoms) and relaxed them with MACE-Field at 0 K until the maximum residual force was below 0.005 eV/Å. We then constructed a path between them by linear interpolation, which mimics the polarization rotation observed in MD (red lines on Fig. 2(b)) and calculated the energy along it under various fields (Fig. S8). Because the intermediate structures were not relaxed, the resulting barrier is an upper bound for this path. At zero field, the energy profile shows a single barrier without local minima, consistent with the continuous transition observed in MD. This upper bound of about 52 meV/f.u. is within the range of AFE→FE barriers reported in previous NEB calculations (about 35–57 meV/f.u.)[15,26,55], suggesting that a rotation path of this type is energetically accessible. As the field increases, the barrier decreases monotonically and *R3c* becomes progressively more stable than *Pbam*, indicating that the field favors the transition from *Pbam* to *R3c* along this path. Note that the field required to substantially lower the barrier in this static 0 K calculation is much higher than the switching field in MD (about 0.42 MV/cm), reflecting the contribution of thermal fluctuations at finite temperature.

Taken together, the double loop in Fig. 1(b) and Fig. 2(a) is driven by a continuous, intermediate-free, and energetically feasible polarization rotation, showing that both the structural evolution and the hysteresis loops in our simulations reliably reflect the microscopic and macroscopic behavior of PZO and can serve as the basis for analyzing strain effects.

## 3.3 Evolution of the hysteresis loop under biaxial strain

We then apply biaxial strain to the *c*-domain geometry described in Sec. 2.3 to model epitaxially strained films. The strain is applied in plane along $a_o$ and $b_o$, with tension taken as positive and compression as negative, and the field is applied out of plane along $c_o$ (Fig. 3(a)).

As shown in Fig. 3(b), the $P$–$E$ loop evolves markedly from compression to tension. At −2% and −3% strain, square hysteresis loops characteristic of FE are obtained, with remanent polarizations of 25.0 and 44.6 $\mu C/cm^2$, respectively; from −1% to +1% strain, the loops become double loops; and at +2% and +3% strain, S-shaped curves without phase switching are obtained. Biaxial compression thus drives PZO toward FE behavior, whereas tension favors AFE behavior and eventually suppresses field-induced switching, consistent with previous first-principles and experimental studies[10),17)–19),25)]. Unlike experiments, in which different strain conditions are generally realized using different samples, all loops here are obtained under identical simulation conditions except for the applied strain, allowing the evolution of the hysteresis loops to be directly related to strain-induced structural changes.

## 3.4 Competition between antiferroelectric and ferroelectric order under biaxial strain

Figure 4(a) summarizes the switching fields of all loops. For the square loops, the coercive field $E_c$ (Sec. 2.5) required to reverse the polarization increases with compression, from 0.06 MV/cm at −2% to 0.29 MV/cm at −3% strain, indicating an increasingly stable polar state. In contrast, on the tensile side the switching field of the double loops rises with tension, from 0.42 MV/cm at 0% to 0.60 MV/cm at +1% strain, and at +2% and +3% strain the field can no longer drive the transition up to $E_{max}$ at 1 MV/cm, indicating an increasingly stable nonpolar state. Compression and tension thus stabilize two competing zero-field states, a polar state and a nonpolar state, respectively. Below, we examine the structural origin of each, starting from the tensile side.

***Tensile side: enhancement of in-plane antipolar order.*** We quantify the in-plane antipolar order by $A_{AFE}$ (Fig. 4(b)), the effective amplitude of the staggered Pb displacement, which reflects both the degree of order and the magnitude of the in-plane antiparallel Pb displacement without assuming a specific modulation pattern, and which vanishes in the paraelectric and FE phases (see Sec. 2.5 for the definition). At zero field, $A_{AFE}$ at −3% and −2% strain is below the thermal-noise level, consistent with their FE character in hysteresis loop. Above the noise level, $A_{AFE}$ increases monotonically with tension, reaching 0.49 Å at +3% strain, showing that biaxial tension strengthens the in-plane antiparallel Pb displacement. At $E = -1$ MV/cm, $A_{AFE}$ at +3% and +2% strain retains 97% and 96% of its zero-field value, respectively, indicating that the S-shaped curves at these strains arise from an AFE phase that has not switched, with $E_{AFE \to FE}$ above 1 MV/cm.

***Boundary: nonpolar tilted phase at −1% strain***. At −1% strain, $A_{\mathrm{AFE}}$ at zero field is 0.056 Å, only slightly above the thermal-noise level of about 0.04 Å. This weak signal arises almost entirely from an in-plane Pb displacement whose sign alternates layer by layer along $c_{\mathrm{o}}$ ($q$ = (0, 0, ½); Fig. S9(a) and Note S2). Two octahedral rotations, the $a^{-}a^{-}$ tilt and the in-phase $c^{+}$ rotation about $c_{\mathrm{o}}$, are both sizable only at −1% (Fig. S9(c)), and the magnitude of this displacement correlates positively with their product (Fig. S9(d)). This is the A-site displacement induced by the trilinear coupling between the antiphase and in-phase rotations, directed perpendicular to the $c^{+}$ rotation axis[56] (Fig. S9(b)). The Pb displacement at −1% is therefore an improper antipolar distortion induced by the octahedral rotations, rather than the spontaneous antiparallel displacement of the *Pbam*-derived AFE phase, and the zero-field state is a nonpolar tilted phase lying between the AFE and FE regimes. Accordingly, the double loop at −1% corresponds to a nonpolar-to-FE transition, and its switching field of 0.43 MV/cm is excluded from the $E_{\mathrm{AFE \rightarrow FE}}$ trend.

On the tensile side (0% to +3% strain), $E_{\mathrm{AFE \rightarrow FE}}$ increases from 0% to +1% and exceeds $E_{\mathrm{max}}$ at +2% and +3%, following the increase in $A_{\mathrm{AFE}}$. Biaxial in-plane tensile strain thus strengthens the in-plane antiparallel Pb displacement and raises the field required to destroy this arrangement, indicating a more stable AFE phase at zero field.

***Compressive side: emergence of polarization along $c_{\mathrm{o}}$.*** Biaxial compression elongates the out-of-plane lattice parameter $c_{\mathrm{o}}$ by 0.8%, 2.2%, and 3.7% at −1%, −2%, and −3% strain, respectively, relative to the unstrained structure (Fig. S10). Figure 4(c) shows the zero-field net Pb off-centering along the field direction $c_{\mathrm{o}}$. Because antiparallel or random displacements cancel in the average, only a net polarization along $c_{\mathrm{o}}$ gives a finite value (see Sec. 2.5). A net off-centering appears only at −2% (0.05 Å) and −3% (0.23 Å) strain and increases together with the elongation of $c_{\mathrm{o}}$. Together with the increase in $E_{\mathrm{c}}$ in Fig. 4(a) and the loops in Fig. 3(b), PZO at −3% strain exhibits a pronounced Pb shift and a square loop, corresponding to a stable FE phase, whereas PZO at −2% strain, with a weaker shift and a lower $E_{\mathrm{c}}$, is an FE phase close to the FE phase boundary. Biaxial compression thus induces a spontaneous out-of-plane polarization accompanied by the elongation of $c_{\mathrm{o}}$, and the increasing $E_{\mathrm{c}}$ indicates a more stable FE phase.

In summary, the results on the tensile and compressive sides can be understood within a single picture: biaxial strain changes both the direction in which the lattice is elongated and the preferred orientation of the dipoles dominated by Pb off-centering, and the two change in concert. Under compression, $c_{\mathrm{o}}$ elongates and the dipoles align uniformly along the field direction, whereas under tension, the lattice expands in plane and the in-plane dipoles are enhanced. This is consistent with the known strain–polarization coupling in ferroelectric thin films[57),58)]. In PZO, however, the in-plane dipoles remain antiparallel, so tension strengthens the AFE order instead. The in-plane antiparallel Pb displacement and the uniform Pb off-centering along $c_o$ therefore compete as the strain varies, and at −1% strain, the boundary between them, both are suppressed and a nonpolar tilted phase dominated by octahedral rotations emerges. Accordingly, from compression to tension, the hysteresis behavior of PZO falls into four classes (Table I): FE → FE square loops (−3%, −2%), nonpolar tilted phase → FE double loops (−1%), AFE → FE double loops (0%, +1%), and non-switching AFE (+2%, +3%).

## 4. Conclusions

We investigated the effect of biaxial strain on the electric-field-induced AFE–FE switching of *c*-oriented $PbZrO_3$ using MD simulations with a MACE-Field model fine-tuned for PZO, which predicts both atomic forces and structure-dependent Born effective charges. Since the polarization response and the atomic structure are obtained from the same trajectories, the macroscopic hysteresis can be related directly to the microscopic structure. For unstrained PZO at 400 K, the simulated switching field and saturation polarization fall within the range of thin-film experiments, and the transition proceeds from *Pbam* to $R3c$ by continuous rotation of local Pb displacements along an energetically feasible path.

Under biaxial strain from −3% to +3%, the hysteresis loop evolves from square FE loops under compression, through double loops, to non-switching S-shaped curves under tension. Tension strengthens the in-plane antiparallel Pb displacement, raising the AFE→FE switching field from 0.42 MV/cm at 0% to 0.60 MV/cm at +1%, until switching no longer occurs within 1 MV/cm at +2% and +3% strain. Compression elongates the out-of-plane lattice parameter and induces spontaneous Pb off-centering along the field, producing square loops whose coercive field increases from 0.06 MV/cm at −2% to 0.29 MV/cm at −3% strain. These opposite trends reflect a competition between in-plane antipolar order and out-of-plane polarization. At −1% strain, where both are suppressed, a nonpolar tilted phase appears with a weak improper antipolar Pb displacement induced by the trilinear coupling between the $a^-a^-$ tilt and the $c^+$ rotation. Since this phase still shows a double loop, the loop shape alone cannot distinguish it from the AFE phase with spontaneous antiparallel Pb displacement; analysis of the atomic structure is required.

Strain therefore determines the hysteresis of PZO by shifting the balance between in-plane antipolar order and out-of-plane polarization, thereby setting both the loop shape and the switching field. The results provide an atomistic basis for tuning these parameters through epitaxial strain for energy-storage and actuator applications.

## Acknowledgments

This study was supported by the Ministry of Education, Culture, Sports, Science and Technology (MEXT, 26K22608, 26K01205, 25K24645). P.-Y.C. acknowledges support from JST SPRING (Grant No. JPMJSP2108). The computations were performed using resources provided by Genkai, the Research Institute for Information Technology, Kyushu University.

# Figures

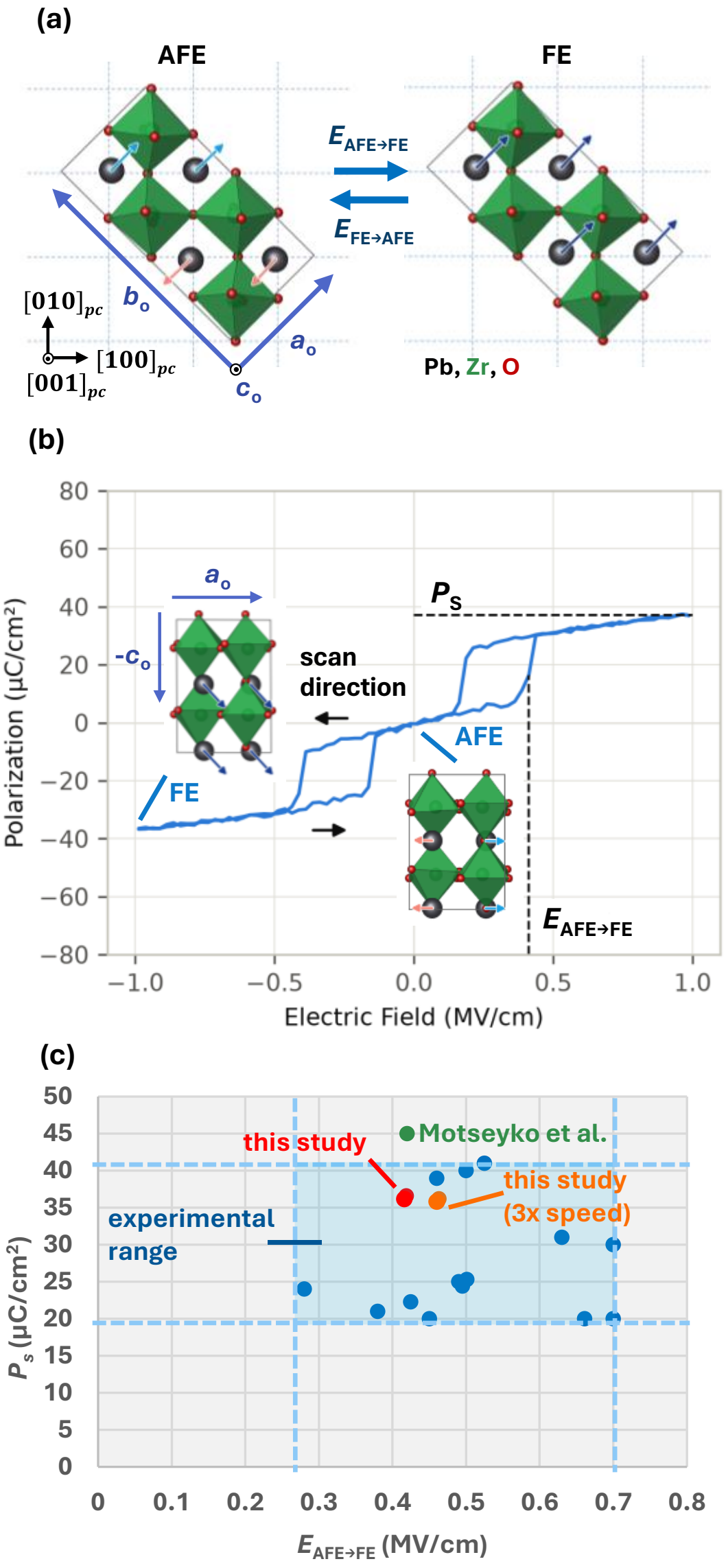

**Fig. 1.** AFE→FE switching of unstrained $PbZrO_3$ at 400 K. (a) Time-averaged structures of the AFE *Pbam* phase ($E = 0$) and the FE $R3c$ phase ($E = -1$ MV/cm), viewed along the field direction $c_o \parallel [001]_{pc}$; the 40-atom cell is shown. Arrows are Pb displacements from the $O_{12}$-cage centroid (×8): along $+a_o$ (light blue), $-a_o$ (red), and $+a_o/-c_o$ (dark blue). Dashed lines are pseudocubic lattice lines along $[100]_{pc}$ and $[010]_{pc}$, with $ZrO_6$ octahedra centered in the squares; the intersections mark the ideal Pb sites of the undistorted cubic perovskite. (b) $P$–$E$ loop from one of the two MD simulations (1080-atom supercell, $E \parallel c_o$), where $P$ is the polarization component along $E$. $P_s$ is $P$ at 1 MV/cm, and $E_{AFE→FE}$ is the field at the maximum of $d|P(E) - P(0)|/d|E|$. Insets: AFE and FE structures viewed along $b_o$. (c) $E_{AFE→FE}$ versus $P_s$. Red: this study at the standard sweep rate ($2.5 \times 10^{-6}$ MV/(cm·fs)), averaged over four switching events; orange: three times that rate; green: MD by Motseyko et al.[24], with $P_s$ read from their loop at 1 MV/cm; blue: room-temperature film experiments[12,16,46–54]. Dashed lines and the shaded area indicate the experimental range.

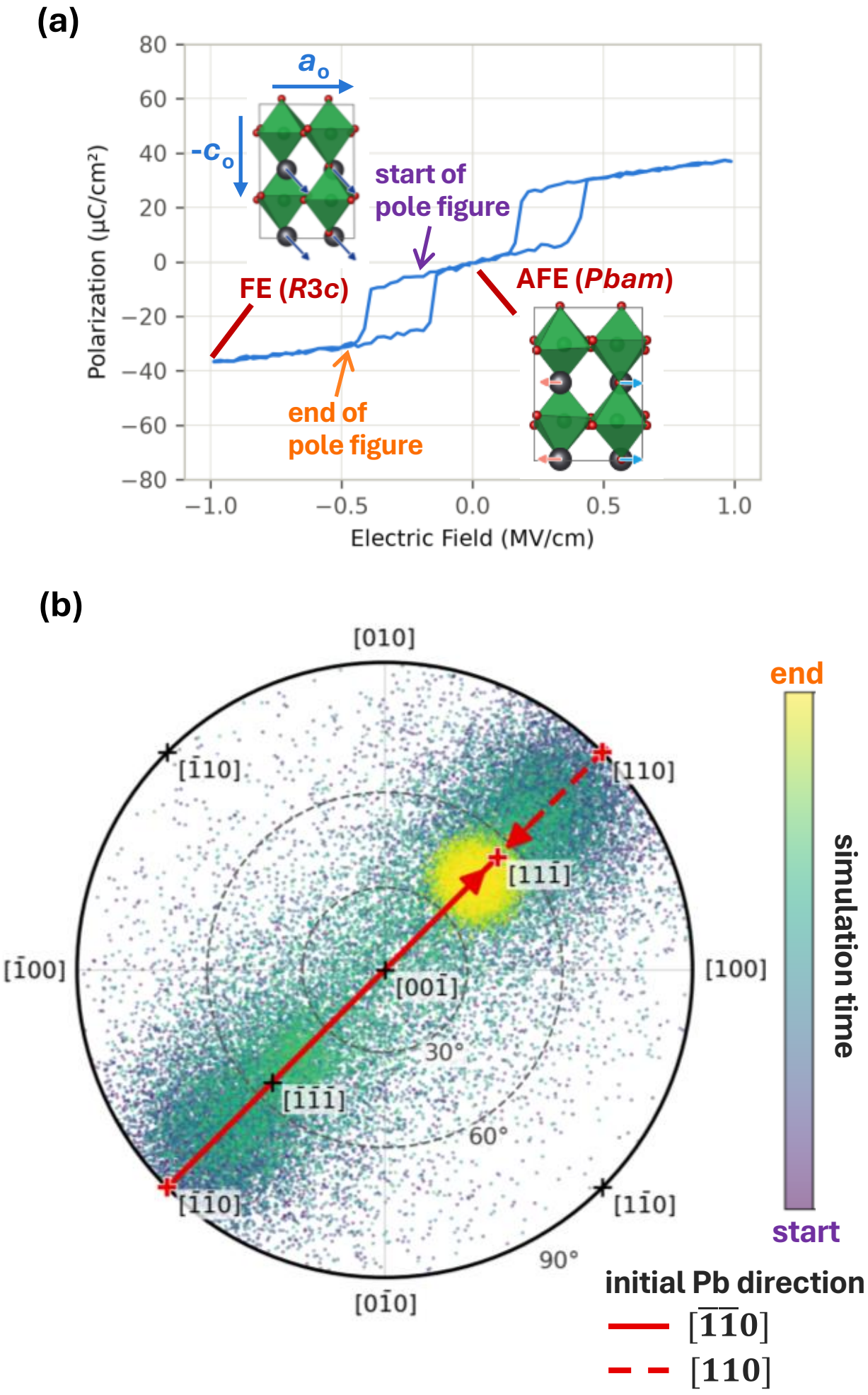

**Fig. 2.** Local polarization rotation during AFE→FE switching. (a) Same *P–E* loop as Fig. 1(b). Arrows mark the start (−0.183 MV/cm) and end (−0.492 MV/cm) of the interval plotted in (b), on the first 0 → −1 MV/cm branch. (b) Stereographic pole figure centered on the field direction $[00\bar{1}]_{pc}$. Each point is the direction of one Pb displacement from its $O_{12}$-cage centroid; points are shown for all Pb in 1235 snapshots between the start and end in (a). Color indicates time from start (purple, −0.183 MV/cm) to end (yellow, −0.492 MV/cm). Dashed circles mark angles of 30°, 60°, and 90° from the field. Red lines are the linear interpolation paths used for the energy calculations in Fig. S8, for Pb starting along $[\bar{1}\bar{1}0]_{pc}$ (solid) and $[110]_{pc}$ (dashed).

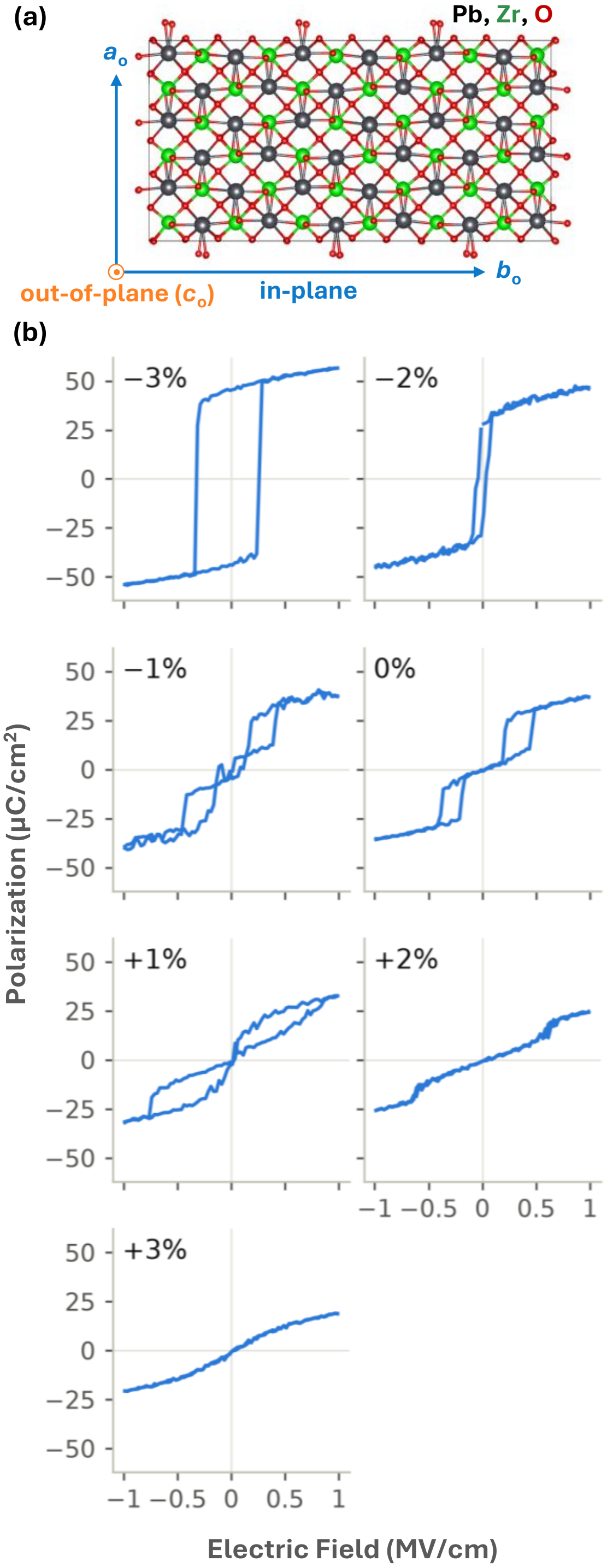

**Fig. 3.** Biaxial strain effect on the *P–E* loop. (a) 3 × 3 × 3 *Pbam* supercell (1080 atoms) viewed along $c_o$. Biaxial strain from −3% (compressive) to +3% (tensile) is applied by scaling the in-plane lengths $a_o$ and $b_o$ by 0.97–1.03 relative to the unstrained lattice at 400 K and then fixing them. The out-of-plane length $c_o$ and the shear components are free to relax. The field is applied out of plane along $c_o$. (b) Stabilized *P–E* loops at each strain, obtained at a sweep rate of $2.5 \times 10^{-6}$ MV/(cm·fs).

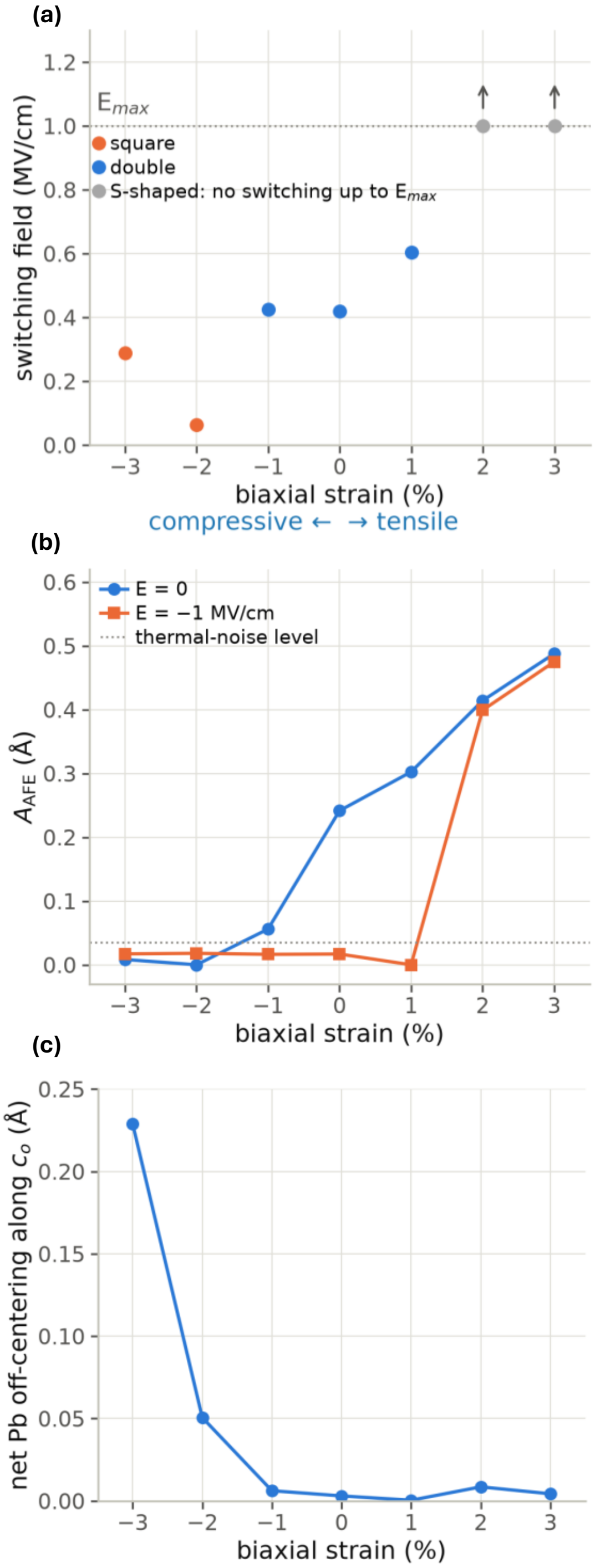

**Fig. 4.** Strain dependence of the switching field and Pb displacements. (a) Switching field versus biaxial strain: coercive field for square loops, and the switching field for double loops ($E_{\mathrm{AFE \rightarrow FE}}$ from 0% to +1% strain; nonpolar-to-FE switching at −1% strain). Each point averages four switching events from two simulations at 0% strain, and two events from one simulation at other strains (individual values in Fig. S6). Arrows at +2% and +3% strain indicate no switching up to $E_{\mathrm{max}}$ at 1 MV/cm. (b) Antipolar amplitude $A_{\mathrm{AFE}}$, the root-mean-square amplitude of the ordered in-plane antiparallel Pb displacement, at $E = 0$ and −1 MV/cm. The dotted line marks the thermal-noise level. (c) Net Pb off-centering along $c_{\mathrm{o}}$ at $E = 0$, the absolute value of the $c_{\mathrm{o}}$ component of the Pb displacement averaged over all 216 Pb. In (b) and (c), Pb displacements are taken from the $O_{12}$-cage centroid in time-averaged structures.

**Table I.** Zero-field phases and hysteresis properties of $PbZrO_3$ at 400 K under biaxial strain.

| strain | zero-field phase | net Pb off-centering along $c_o$ (Å) | $A_{AFE}$ (Å) (noise level: 0.04) | hysteresis response | switching field (MV/cm) |
|---|---|---|---|---|---|
| **−3%** | polar along $c_o$ | 0.229 | 0.01 | FE → FE, square loop | 0.29 ($E_c$) |
| **−2%** | weakly polar along $c_o$ | 0.051 | 0.00 | FE → FE, square loop | 0.06 ($E_c$) |
| **−1%** | nonpolar, tilted | 0.006 | 0.06 | nonpolar → FE, double loop | 0.43 |
| **0%** | AFE | 0.003 | 0.24 | AFE → FE, double loop | 0.42 |
| **+1%** | AFE | 0.000 | 0.30 | AFE → FE, double loop | 0.60 |
| **+2%** | AFE | 0.008 | 0.41 | non-switching | >1 |
| **+3%** | AFE | 0.004 | 0.49 | non-switching | >1 |

# Supplementary Information

# Structural origin of antiferroelectric-ferroelectric crossover in $PbZrO_3$ under biaxial strain with machine-learning molecular dynamics

Chih-Lun Hsu[1], Ryotaro Sahashi[1], Po-Yen Chen[1], Yinan Wang[1], and Teruyasu Mizoguchi[1,2]*

[1] *Department of Materials Engineering, The University of Tokyo, Bunkyo, Tokyo 113-8656, Japan*

[2] *Institute of Industrial Science, The University of Tokyo, Meguro, Tokyo 153-8505, Japan*

*E-mail: teru@iis.u-tokyo.ac.jp

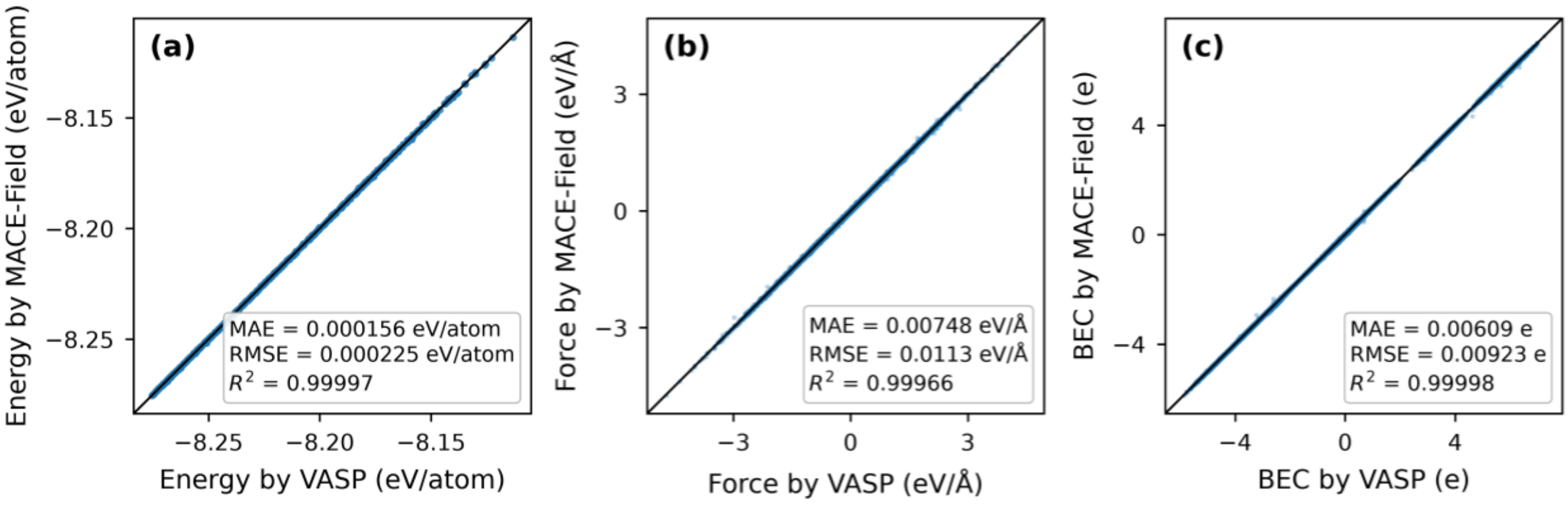

**Fig. S1.** Parity plots of MACE-Field predictions versus DFT (VASP, PBEsol) reference values for the held-out test set: (a) energies, (b) force components, and (c) Born effective charge (BEC) tensor components, with BECs computed by DFPT. Solid lines indicate $y = x$. The mean absolute error (MAE), root-mean-square error (RMSE), and $R^2$ are given in each panel.

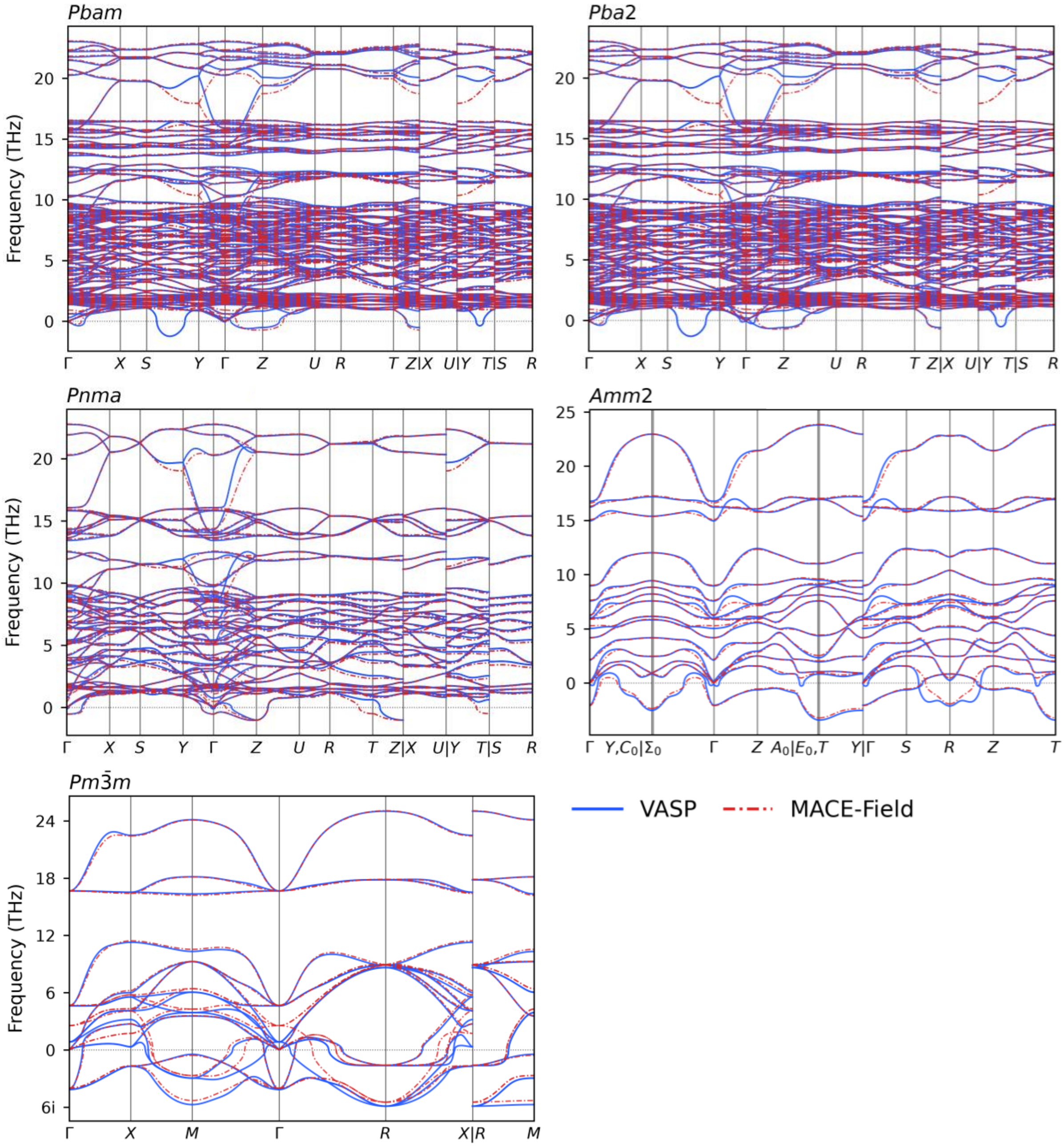

**Fig. S2.** Phonon dispersions of $PbZrO_3$ in the *Pbam*, *Pba*2, *Pnma*, *Amm*2, and $Pm\bar{3}m$ phases, calculated by the finite-displacement method with DFT (VASP, blue solid lines) and MACE-Field (red dash-dotted lines). Negative frequencies denote imaginary modes.

## Note S1. Supercell-size convergence of the antipolar order and $T_c$

*Pbam* supercells from $1×1×1$ to $4×4×4$ were cooled from 600 to 0 K at 1 K/ps under zero field (Fig. S3), using the same NPT settings as in Sec. 2.4 of the main text. The antipolar order was quantified by the antipolar Pb amplitude $m$: the Pb displacements relative to their $O_{12}$-cage centroids, with their mean subtracted, were Fourier transformed over the commensurate wave vectors $q = (\xi, -\xi, 0)_{pc}$, and $m$ is the largest amplitude, normalized such that an ideal ↑↑↓↓ pattern (*Pbam*, $\xi = 1/4$) with displacement $u$ gives $m = u$. $T_c$ was obtained by fitting $\langle m^2 \rangle$, the mean of $m^2$ in 10 K bins, with $\langle m^2 \rangle = b + A \cdot \max(T_c - T, 0)$. This form follows from Landau theory, in which the squared order parameter increases linearly with $T_c - T$ below a continuous transition[1]; although the AFE transition of $PbZrO_3$ is first order[2], it was used here to locate the onset of the gradual ordering observed in the finite supercells during continuous cooling. The fit was repeated with lower bounds $T_{min}$ of 300, 350, and 400 K, and the median is reported. The $3×3×3$ and $4×4×4$ supercells reach the *Pbam* ground state with comparable structures and $T_c$ close to experiment (Table S1), whereas the $2×2×2$ supercell gives a lower $T_c$. The $3×3×3$ supercell was therefore adopted.

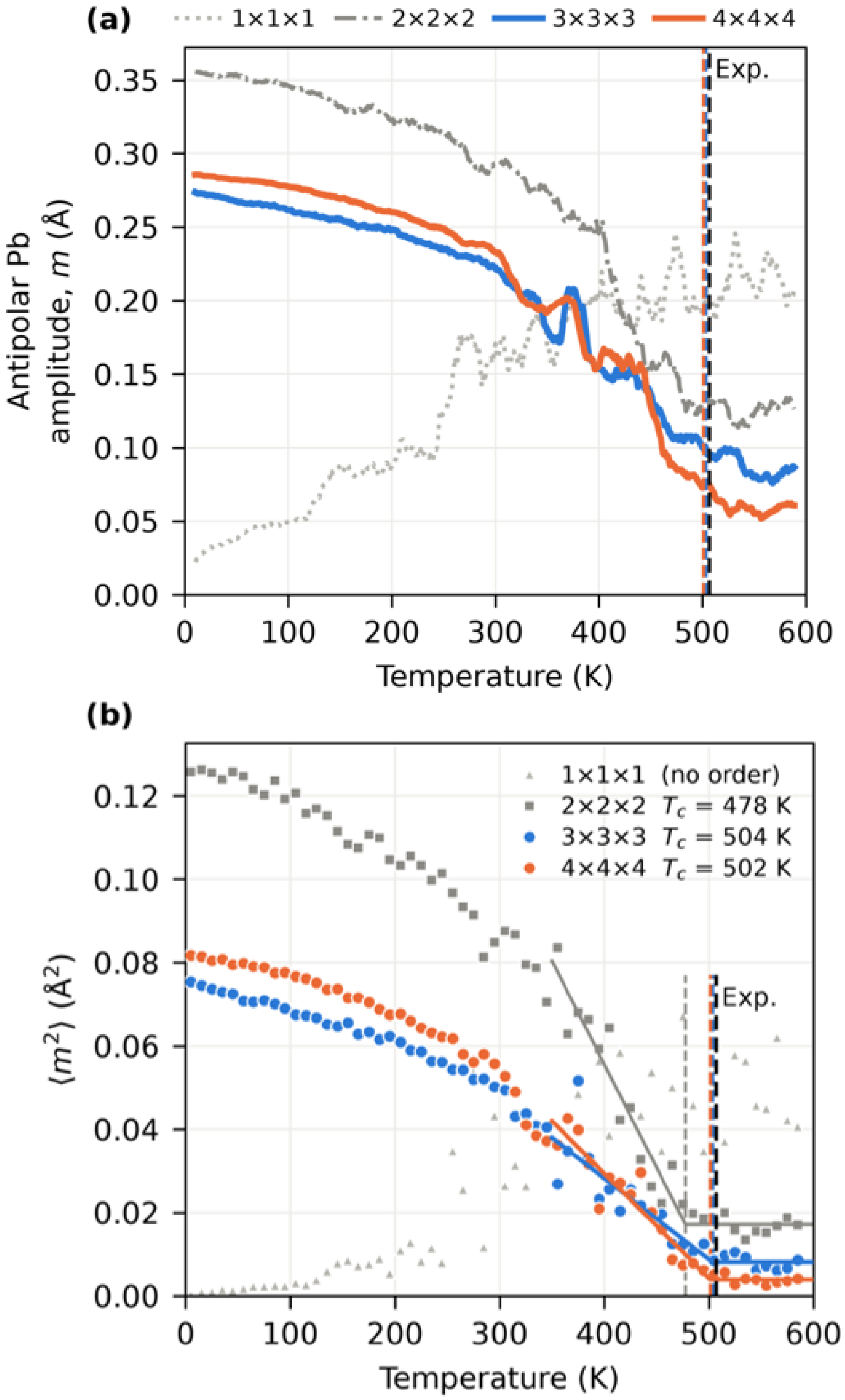

**Fig. S3.** Supercell-size dependence of the antiferroelectric ordering during zero-field cooling from 600 to 0 K at 1 K/ps. (a) Antipolar Pb amplitude $m$ (21 K running means) of 1×1×1 to 4×4×4 *Pbam* supercells. (b) $\langle m^2 \rangle$ averaged in 10 K bins (symbols) and linear fits below $T_c$ (solid lines). For each supercell, the fit giving the median $T_c$ is shown from its lower bound $T_{min}$; no fit is shown for 1×1×1, which does not develop antipolar order. In both panels, colored dashed lines indicate the fitted $T_c$ and the black dashed line the experimental $T_c$[2),3)].

**Table S1.** Structural characteristics of the supercells obtained from the cooling simulations in Fig. S3, compared with experiment.

| Supercell | Atoms | $m_0$ (Å)[a] | $\xi$ [b] | $a^-a^-$ tilt (°)[a] | $c^-$ rotation (°)[a] | $a_o$ (Å)[c] | $b_o$ (Å)[c] | $c_o$ (Å)[c] | $V$ ($Å^3$)[c] | $T_c$ (K)[d] |
| --- | --- | --- | --- | --- | --- | --- | --- | --- | --- | --- |
| 1×1×1 | 40 | 0.03 | - | 8.3 | 5.9 | 5.876 | 11.769 | 8.271 | 571.7 | - |
| 2×2×2 | 320 | 0.35 | 1/4[e] | 10.1 | 0.1 | 5.881 | 11.773 | 8.254 | 571.5 | 478 |
| 3×3×3 | 1080 | 0.27 | 1/4 | 10.3 | 0.1 | 5.879 | 11.761 | 8.264 | 571.4 | 504 |
| 4×4×4 | 2560 | 0.28 | 1/4 | 10.2 | 0.1 | 5.877 | 11.767 | 8.252 | 570.7 | 502 |
| Exp. | - | - | 1/4 | - | - | 5.8878[f] | 11.7890[f] | 8.2527[f] | 572.83[f] | 506–508[g] |

[a] Averaged over 0–50 K.

$m_0$ is the low-temperature value of the antipolar Pb amplitude $m$.

The antiphase $ZrO_6$ rotation angles $\theta_P$, $\theta_Q$, and $\theta_R$ about $[100]_{pc}$, $[010]_{pc}$, and $[001]_{pc}$ were obtained from the R-point ($q = (½, ½, ½)_{pc}$) component of the O displacements from their ideal perovskite sites. The $a^-a^-$ tilt is $(\theta_P^2 + \theta_Q^2)^{1/2}$, and the $c^-$ rotation is $\theta_R$.

[b] Dominant wave vector $q = (\xi, -\xi, 0)_{pc}$ of the antipolar modulation at low temperature.

[c] Averaged over 393–403 K during cooling, per *Pbam* unit cell.

[d] Median of the fits in Fig. S3(b) with $T_{min}$ = 300, 350, and 400 K.

[e] Ordered along the symmetry-equivalent $(\xi, \xi, 0)_{pc}$ direction.

[f] From neutron diffraction at 398 K.[4)]

[g] Refs. 2) and 3).

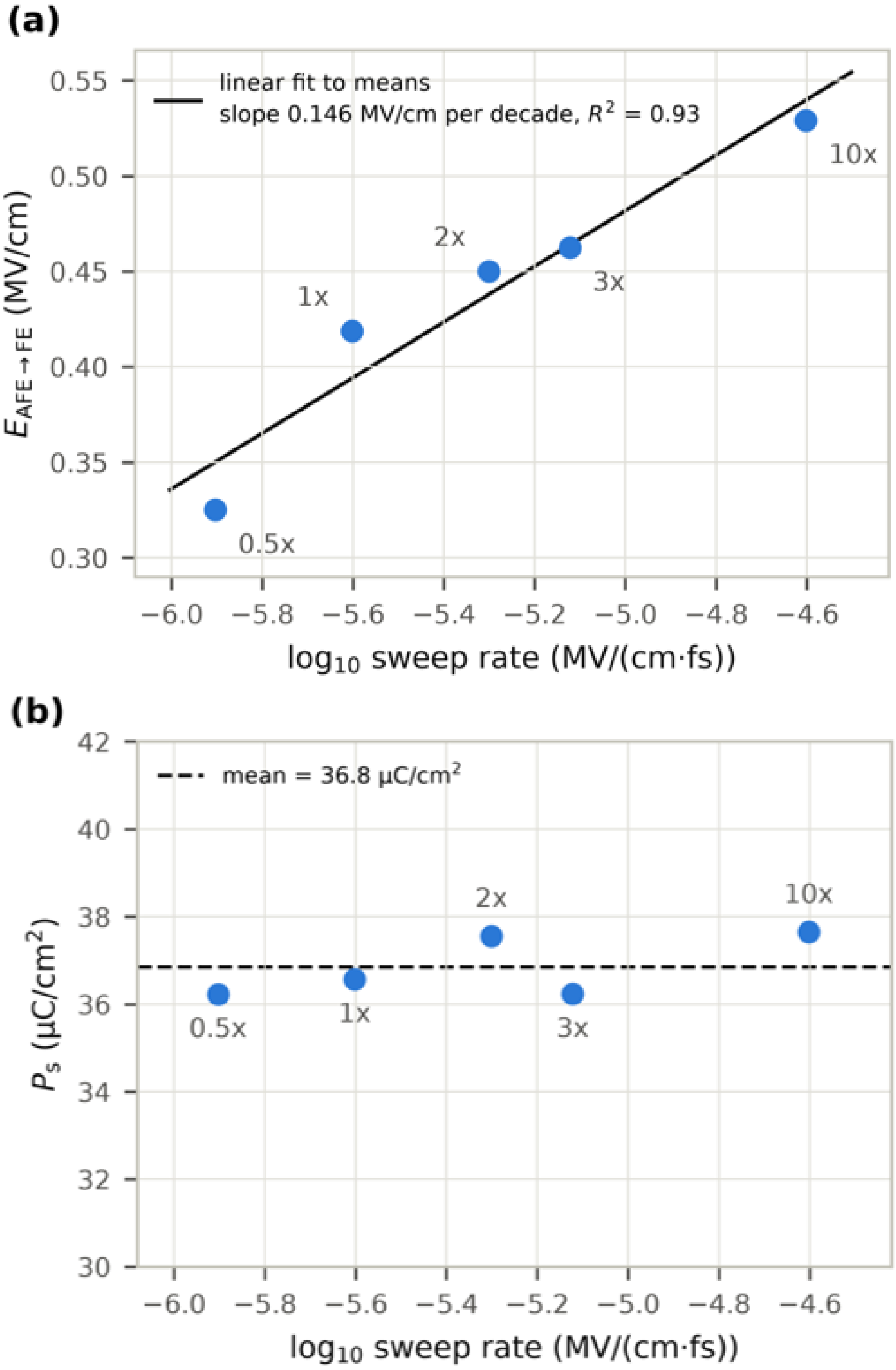

**Fig. S4.** Sweep-rate dependence of (a) $E_{AFE→FE}$ and (b) $P_s$ for unstrained $PbZrO_3$ at 400 K. Rates range from 0.5 to 10 times the standard rate, where 1× corresponds to $2.5 × 10^{-6}$ MV/(cm·fs). Each point is the mean of four switching events from two simulations. The solid line in (a) is a linear fit against $\log_{10}$(sweep rate), giving a slope of 0.146 MV/cm per decade ($R^2 = 0.93$). The dashed line in (b) is the mean over all rates (36.8 $μC/cm^2$).

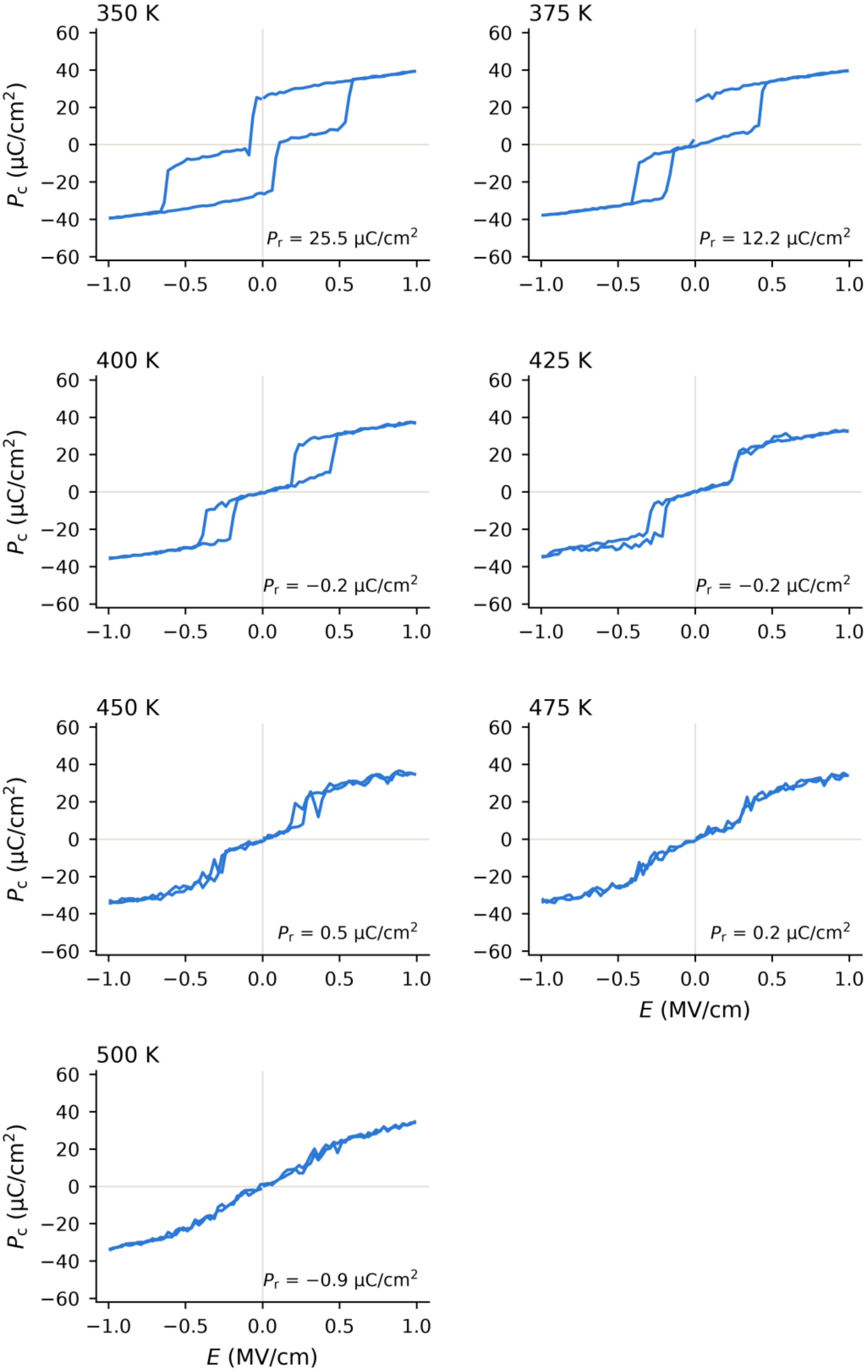

**Fig. S5.** *P–E* loops of unstrained $PbZrO_3$ from 350 to 500 K, obtained at the standard sweep rate ($2.5 \times 10^{-6}$ MV/(cm·fs)). The remanent polarization is given as $P_r = (P_r^+ - P_r^-)/2$, the average of the remanent polarizations at $E = 0$ on the branches returning from $-E_{max}$ ($P_r^-$) and from $+E_{max}$ ($P_r^+$).

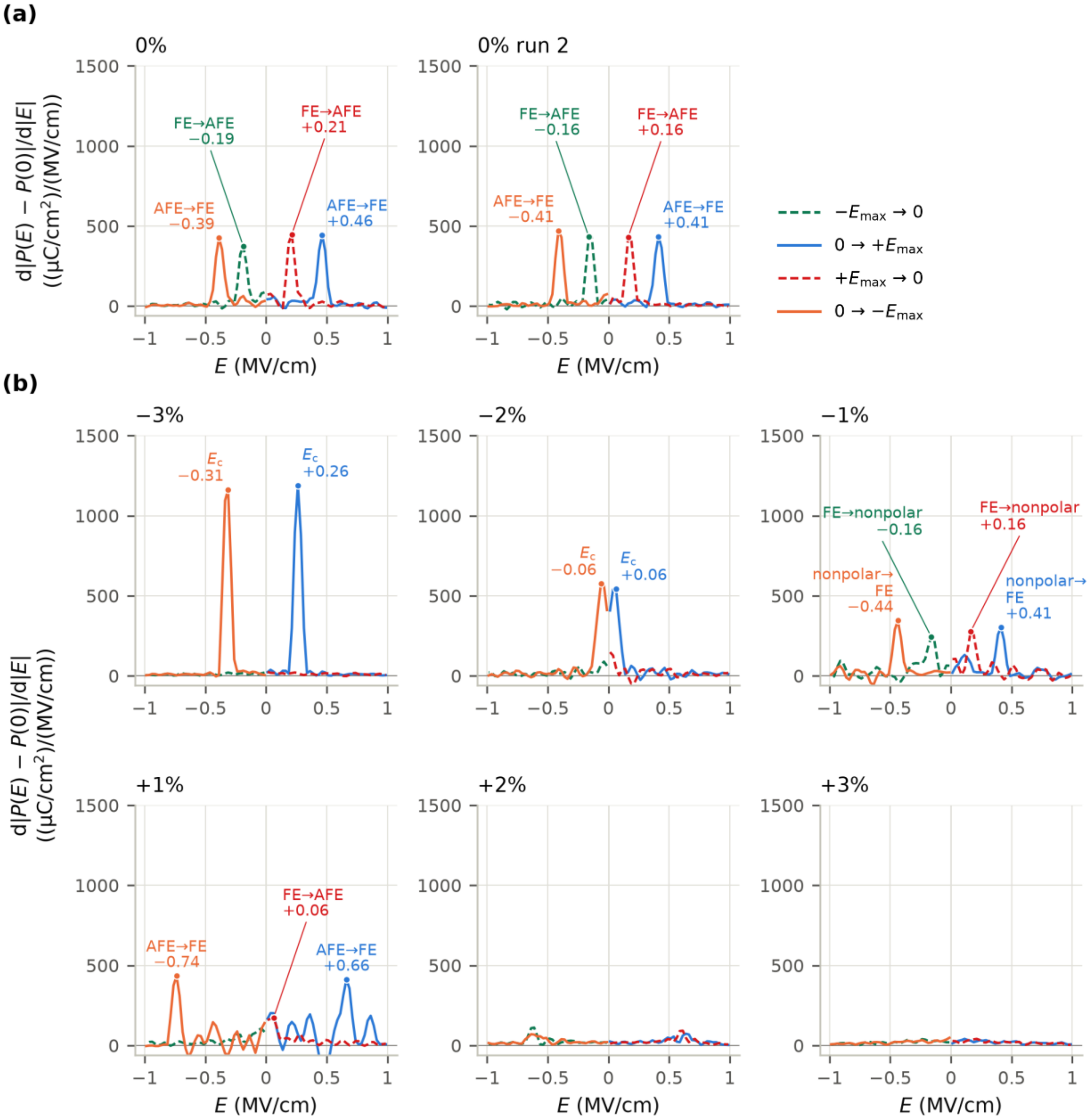

**Fig. S6.** $d|P(E) - P(0)|/d|E|$ versus $E$ for all analyzed loops of $PbZrO_3$ at 400 K. (a) Unstrained, two independent simulations. (b) Biaxial strains from −3% to +3%. Derivatives were taken from the field-bin-averaged loops after a three-bin moving average. Green, blue, red, and orange curves are the $-E_{max} \rightarrow 0$, $0 \rightarrow +E_{max}$, $+E_{max} \rightarrow 0$ and $0 \rightarrow -E_{max}$ sweeps, respectively. Each peak is labeled with its switching field (MV/cm). At +2% and +3%, no peak meets the switching criterion, i.e., an increase in $|P - P(0)|$ of at least 15 $\mu C/cm^2$ across ±0.1 MV/cm of the peak field.

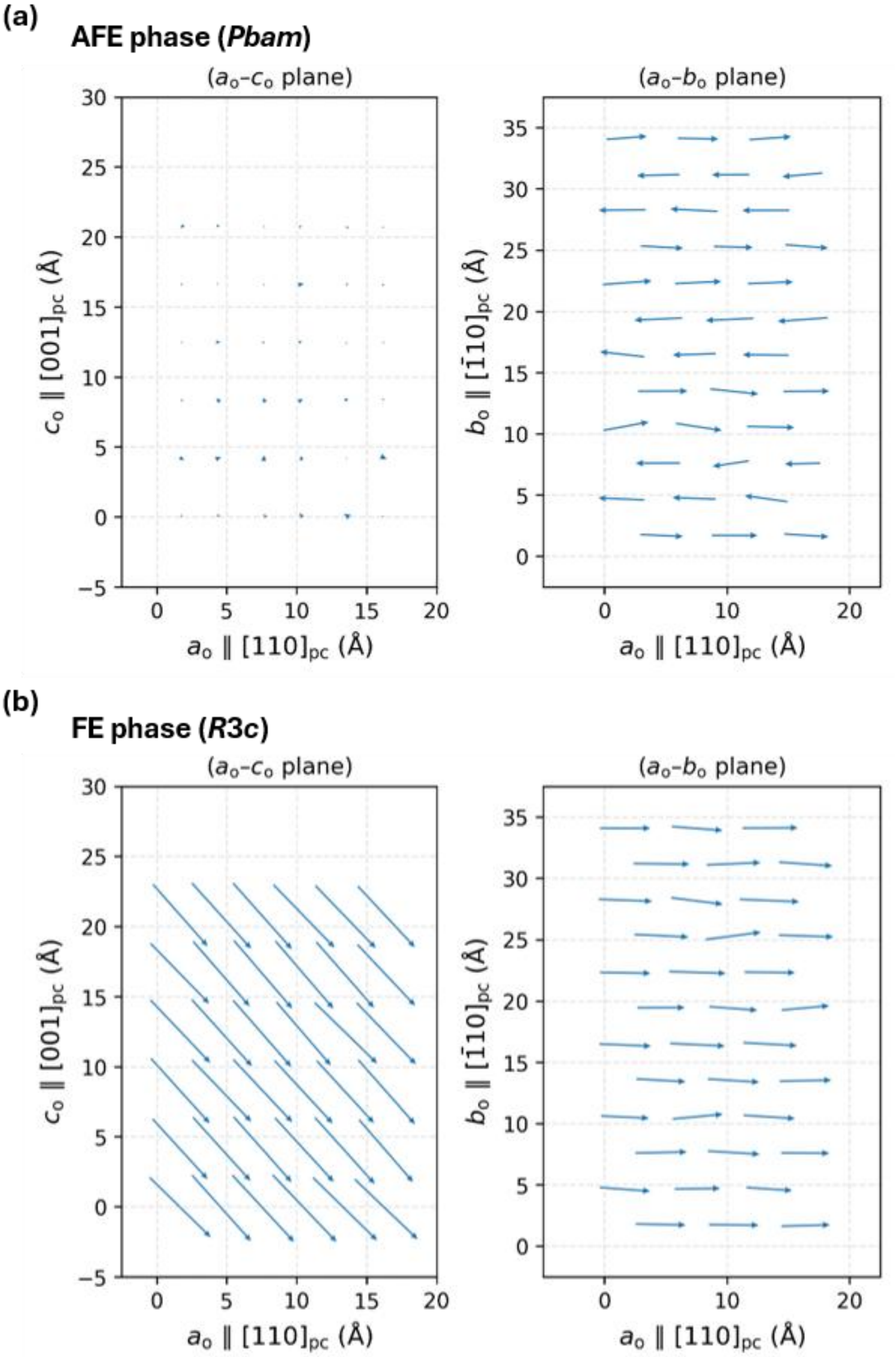

**Fig. S7.** Pb displacement maps of unstrained $PbZrO_3$ at 400 K. (a) AFE *Pbam* phase at $E = 0$. (b) FE *R*3*c* phase at $E = -1$ MV/cm. Each phase is projected onto the $a_o$–$c_o$ plane (left) and the $a_o$–$b_o$ plane (right). Displacements are taken from the $O_{12}$-cage centroid in time-averaged structures. Each arrow is the mean displacement of one column of Pb along the projection axis (magnified ×15, centered on the column position), so that opposite displacements in different layers of a column cancel.

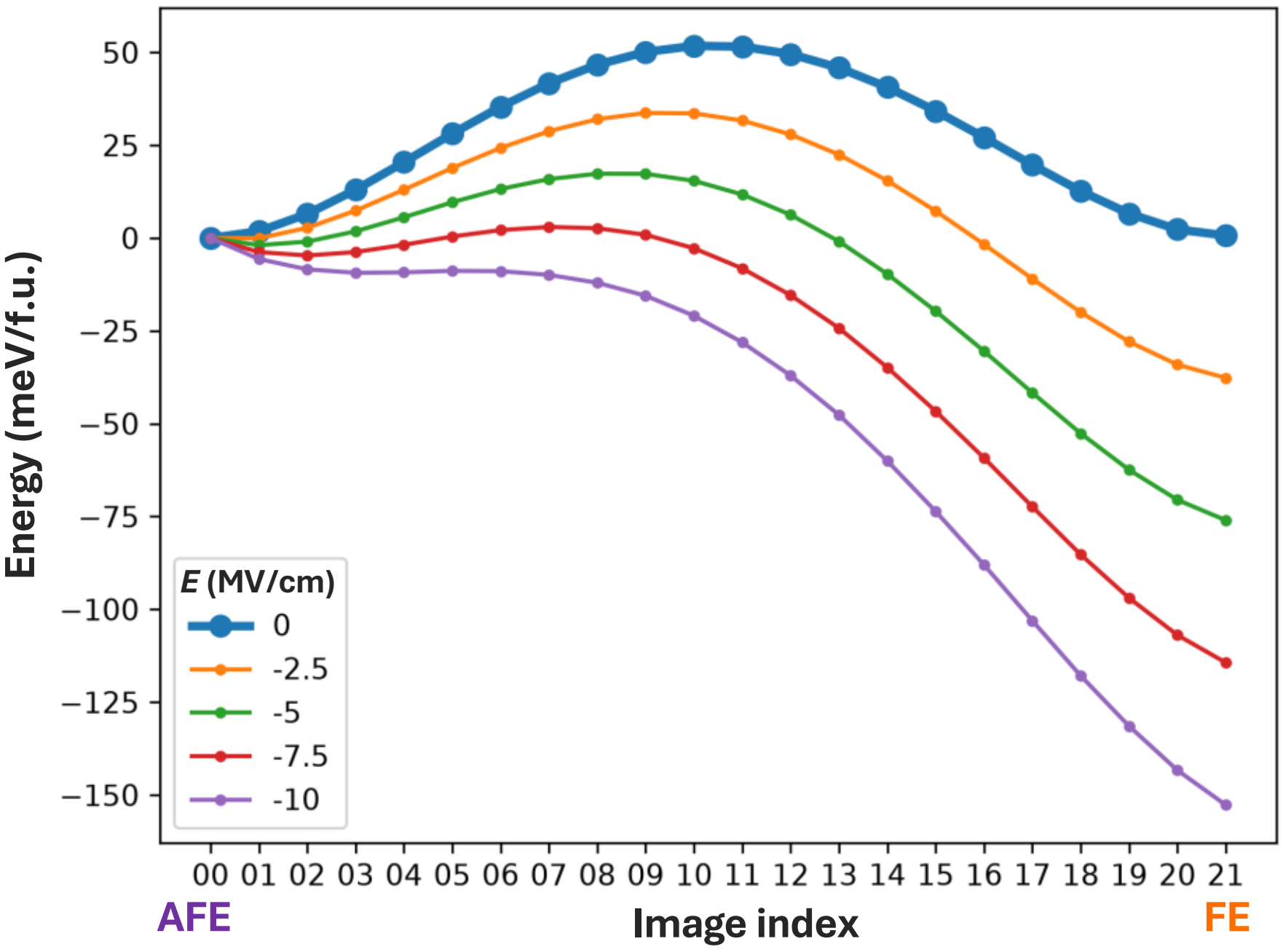

**Fig. S8.** Energy along the linearly interpolated path from the AFE (image 00) to the FE (image 21) structure of unstrained $PbZrO_3$ under fields of 0 to −10 MV/cm along $c_{\mathrm{o}}$. The endpoints are 0 K-relaxed 1080-atom supercells, and the path follows the rotation in Fig. 2(b). Energies are per formula unit relative to image 00 and include the field term $-E \cdot \Delta d$, where $\Delta d$ is the change in dipole moment obtained from the Born effective charges of each image and the atomic displacements from image 00.

## Note S2. Improper antipolar Pb displacement at −1% strain

The $a^-a^-$ tilt angle is defined as in Table S1. The rotation about $c_o$ was obtained for each Zr from the in-plane azimuths of its four equatorial Zr–O bonds, with the sign reversed in a checkerboard pattern within each layer, and the layer-averaged angles were decomposed into a component with the same sign in every layer ($c^+$) and a component alternating from layer to layer ($c^-$).

At −1%, $A_{\mathrm{AFE}}$ (0.056 Å) arises almost entirely from a single Fourier component, $q = (0, 0, ½)_{\mathrm{pc}}$. This component is an in-plane Pb displacement along $a_o$ that is uniform within each PbO layer and reverses between adjacent layers along $c_o$. It is therefore visible in the $a_o$–$c_o$ projection of Fig. S9(a) but cancels in the $a_o$–$b_o$ projection, where each arrow averages a Pb column along $c_o$. The amplitude of this component, referred to below as the Pb shift alternating along $c_o$, was obtained from the structure factor of the in-plane Pb displacements at this $q$, normalized to equal $u$ for displacements of $\pm u$ alternating layer by layer.

For the $a^-a^-c^+$ pattern, a trilinear coupling between the antiphase tilt, the in-phase rotation, and an A-site displacement with exactly this wave vector and direction is allowed by symmetry, so the induced displacement is proportional to the product of the two rotations[5]. Both rotations are sizable only at −1% (8° and 7°) (Fig. S9(c)); $c^+$ is nearly absent from 0% to +3%, and the $a^-a^-$ tilt nearly vanishes at −2% and −3%. Consistently, the alternating Pb shift is 0.053 Å at −1% and below 0.006 Å at all other strains, and it follows the product of the two angles with a single constant $k = 0.98$ mÅ/deg$^2$ fitted through the zero-field structures (Fig. S9(d)). The displacement at −1% is therefore an improper, rotation-induced distortion rather than a proper antipolar order.

At +3%, the $a^-a^-$ tilt nearly vanishes, whereas the in-plane antipolar Pb displacement is the largest among all strains ($A_{\mathrm{AFE}} = 0.49$ Å, Fig. 4(b) of the main text), showing that strong tension suppresses the octahedral tilts but further strengthens the antipolar Pb order that characterizes the AFE phase.

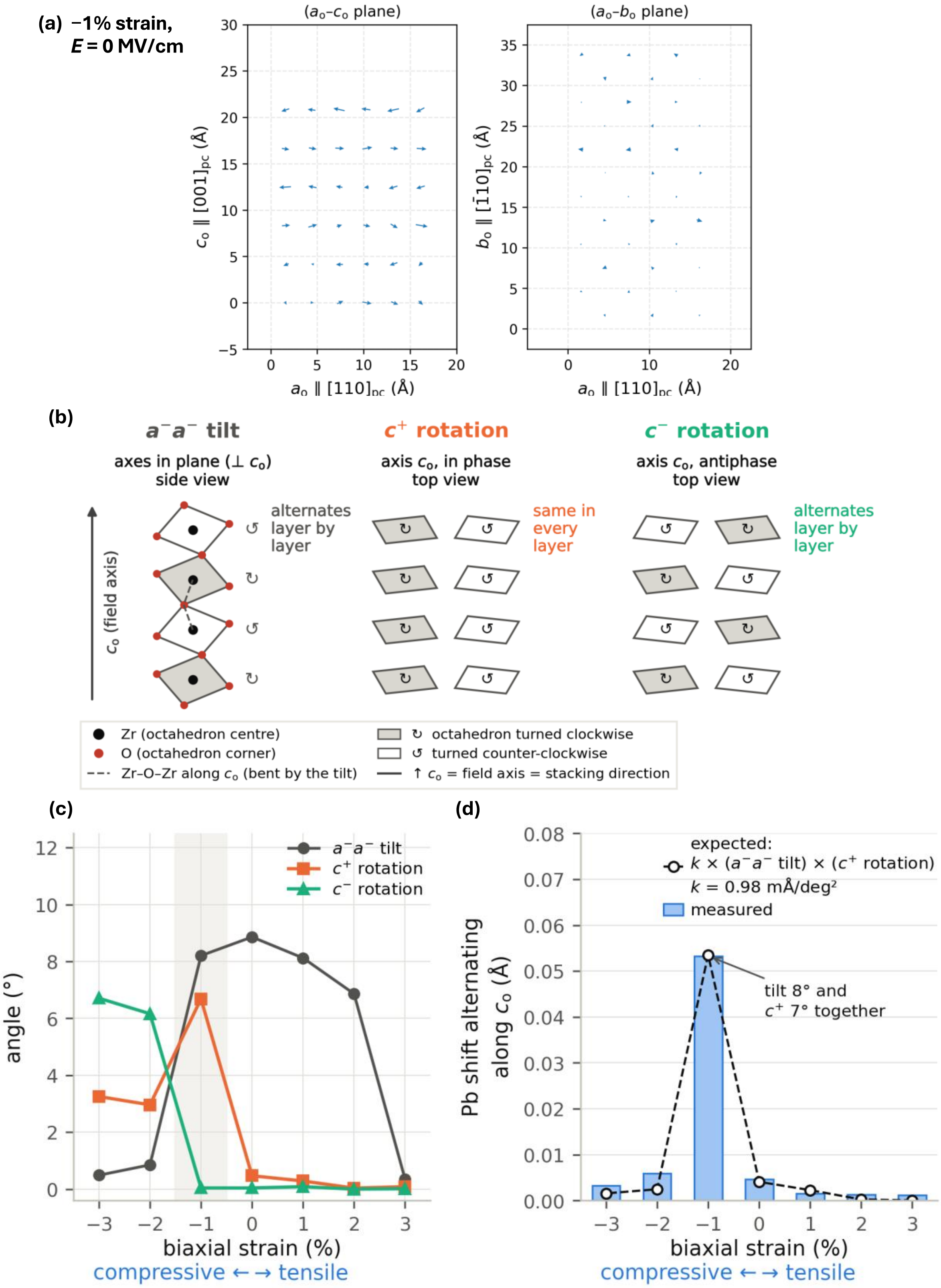

**Fig. S9.** (a) Pb displacement map of the zero-field structure at −1%, projected onto the $a_o$–$c_o$ (left) and $a_o$–$b_o$ (right) planes, drawn as in Fig. S7 (magnified ×15). (b) Schematic of the $a^-a^-$ tilt and the in-phase ($c^+$) and antiphase ($c^-$) rotations. (c) Tilt and rotation angles versus biaxial strain; the shaded region marks −1%. (d) Pb shift alternating along $c_o$ ($q = (0, 0, ½)_{pc}$) (blue bars) compared with $k \times (a^-a^-$ tilt$) \times (c^+$ rotation$)$ (open circles), $k = 0.98$ mÅ/deg$^2$.

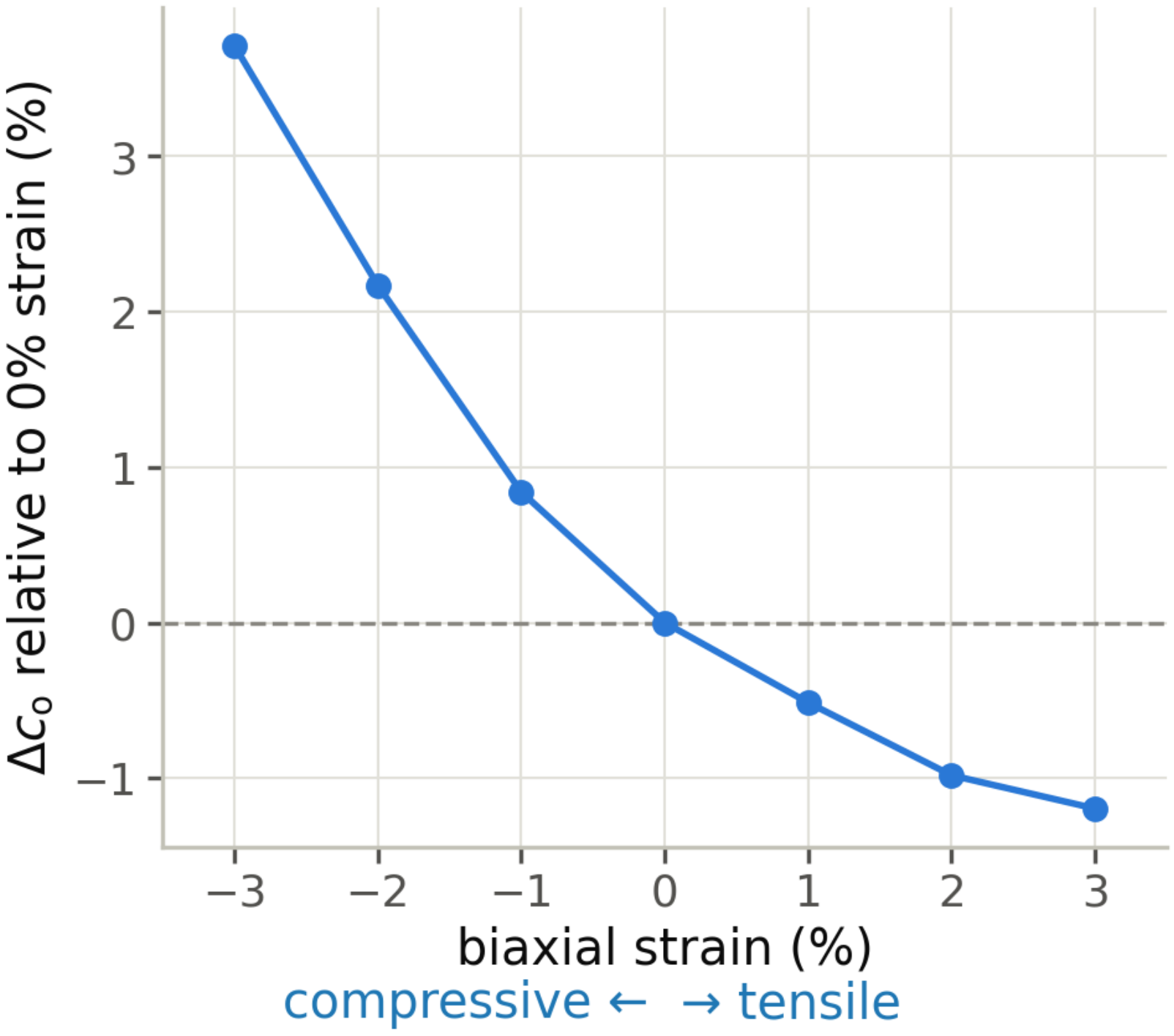

**Fig. S10.** Relative change in the out-of-plane lattice parameter $c_o$ under biaxial strain with respect to the unstrained value, obtained from time-averaged structures at $E = 0$ and 400 K.